\documentclass{aa}

\usepackage{graphicx}
\usepackage{txfonts}
\usepackage{lipsum}
\usepackage{subcaption} 
\usepackage{lscape} 
\usepackage{placeins} 
\usepackage{orcidlink}

\usepackage[utf8]{inputenc} % allow utf-8 input
\usepackage[T1]{fontenc}    % use 8-bit T1 fonts
\usepackage{hyperref}       % hyperlinks
\usepackage{url}            % simple URL typesetting
\usepackage{booktabs}       % professional-quality tables
\usepackage{graphicx}       % figures
\usepackage{amsfonts}       % blackboard math symbols
\usepackage{nicefrac}       % compact symbols for 1/2, etc.
\usepackage{microtype}      % microtypography
\usepackage{xcolor}         % colors
\usepackage{pifont}
\usepackage{tabularx}
\usepackage{subcaption}
\usepackage{graphicx}
\usepackage[normalem]{ulem}
 
\def\ltsima{$\; \buildrel < \over \sim \;$}
\def\simlt{\lower.5ex\hbox{\ltsima}}
\def\gtsima{$\; \buildrel > \over \sim \;$}
\def\simgt{\lower.5ex\hbox{\gtsima}}
\def\kms{\ensuremath{{\rm\,km\,s^{-1}}}}
\newcommand{\Msun}{\ensuremath{{\rm M_\odot}}}
\newcommand{\Gaia}{\textit{Gaia}}

\def\rsun{{\rm\,R_\odot}}

\def\s{\ifmmode \widetilde \else \~\fi}
\def\={\overline}

\def\spose#1{\hbox to 0pt{#1\hss}}

\def\lta{\mathrel{\spose{\lower 3pt\hbox{$\mathchar"218$}}
     \raise 2.0pt\hbox{$\mathchar"13C$}}}
\def\gta{\mathrel{\spose{\lower 3pt\hbox{$\mathchar"218$}}
     \raise 2.0pt\hbox{$\mathchar"13E$}}}
\def\Dt{\spose{\raise 1.5ex\hbox{\hskip3pt$\mathchar"201$}}}    % upper case
\def\dt{\spose{\raise 1.0ex\hbox{\hskip2pt$\mathchar"201$}}}    % lower case

\def\dotsfill{\leaders\hbox to 1em{\hss.\hss}\hfill}

\def\ltsima{$\; \buildrel < \over \sim \;$}
\def\gtsima{$\; \buildrel > \over \sim \;$}
\def\lsim{\lower.5ex\hbox{\ltsima}}
\def\gsim{\lower.5ex\hbox{\gtsima}}
\def\lapp{\ifmmode\stackrel{<}{_{\sim}}\else$\stackrel{<}{_{\sim}}$\fi}
\def\gapp{\ifmmode\stackrel{>}{_{\sim}}\else$\stackrel{<}{_{\sim}}$\fi}

\definecolor{darkblue}{HTML}{1B76D2}

\begin{document}

\title{Gaia's Eleven:}

\subtitle{A 1.31-Day Black Hole Binary and Ten Further Dormant Black Holes discovered through Joint Astrometric and Spectroscopic Modeling of Gaia DR4}

\author{Wassim Tenachi\orcidlink{0000-0001-8392-3836}\inst{1,2,3}\corrauth{wassim.tenachi@astro.unistra.fr}
        \and Rodrigo Ibata\orcidlink{0000-0002-3292-9709}\inst{1}\email{rodrigo.ibata@astro.unistra.fr}
        \and Salvatore Ferrone\orcidlink{0000-0003-1623-6643}\inst{1}\email{ferrone@unistra.fr}
        \and Anirudh Shankar\orcidlink{0009-0008-7455-1880}\inst{1}\email{anirudh.shankar@astro.unistra.fr}
        }

\institute{Universit\'e de Strasbourg, CNRS, Observatoire astronomique de Strasbourg, UMR 7550, F-67000 Strasbourg, France
           \and Ciela -- Montreal Institute for Astrophysical Data Analysis and Machine Learning
           \and Mila -- Quebec Artificial Intelligence Institute
           }

   \date{Received December 18, 2026}

  \abstract
   {
\Gaia{} is beginning to reveal a population of dormant black holes in the Milky Way through the orbital motion of their luminous companions. These systems offer a unique window into the final stages of massive-star evolution and the dynamical processes operating in dense stellar environments. Yet could the most extreme systems, whose stars swing by hundreds of \kms{} from one visit to the next, be precisely those that the \Gaia{} pipeline discards?
 
We searched the \Gaia{} DR4 epoch data directly, analysing the astrometry of 77 million stars and re-measuring radial velocities from the individual epoch spectra of 40 million stars, irrespective of their published velocity validity flags. Our search recovers all 17 previously identified \Gaia{} black holes. With stringent selection criteria, we identify a single new system, \Gaia{} DR4 4477619404565816448 (BH27), which we dub Djoua. In this remarkable system, only 376~pc away, a solar-type dwarf and an unseen companion of $9.4\,\Msun$ approach to within $11.0\,\rsun$ of one another at periastron. Their orbital period of 1.31~days makes Djoua the shortest-period detached black hole binary known.

\Gaia{} flagged all 35 of its epoch velocities as invalid. Yet the orbit is independently detected in the astrometry, no light from the companion is detected, and three independent photometric surveys reveal the tidal distortion of the visible star. Relaxing our selection criteria yields ten further black hole candidates, substantially enlarging the population available for study. Paradoxically, the very signatures that make the most extreme dormant black holes detectable can also cause them to be overlooked. Finding them requires returning to the individual epoch spectra.
}


\maketitle
\nolinenumbers

\begin{figure*}[t]
  \centering
  \includegraphics[width=1.\hsize]{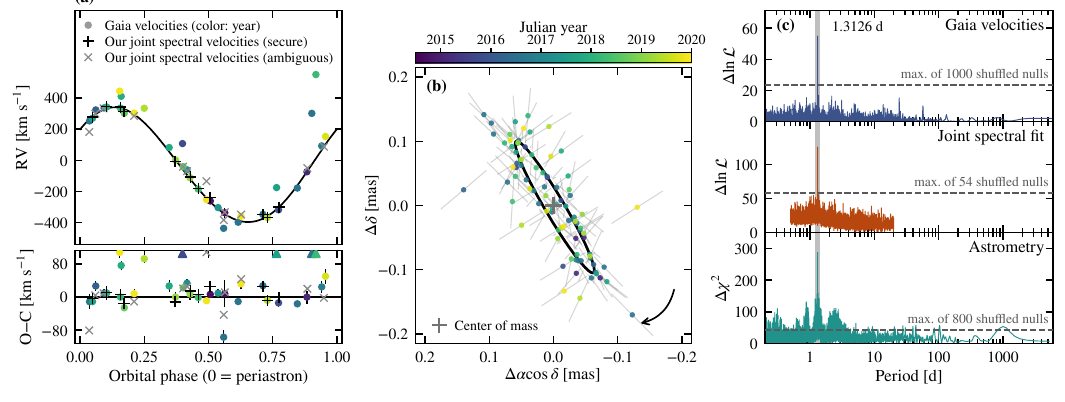}
\caption{\textbf{Djoua system (BH27) : \Gaia{} velocities and astrometry independently show the same 1.31-day orbit.}
\textit{(a)} Epoch velocities from \Gaia{} (circles) and from our own method of the same spectra (crosses), colored by year, with the joint fit and residuals.
\textit{(b)} Photocenter orbit on the sky, with each transit's along-scan residual added to the model position.
\textit{(c)} Periodograms of the \Gaia{} velocities, of the spectra themselves (joint spectral method, without individual velocities), and of the astrometry; dashed lines mark the highest peaks obtained after shuffling the epochs. Triangles at the upper or lower edge of the left panels mark velocities that fall above or below the plotted range.}
\label{fig:orbit}
\end{figure*} 

\section{Introduction}

% Accroche
For half a century, the black holes of our Galaxy have been found almost only when they feed, when gas pulled from a companion star heats up and shines in X-rays \citep{CygnusFirstBH}. Yet most stellar-mass black holes should be dormant, quietly orbiting an ordinary star, betraying themselves only through the  pull they exert on it. The \Gaia{} mission has now begun to reveal this hidden population \citep{HansBH2022, HansBHRed, GaiaBH3, GaiaBH26}. These discoveries, however, are built on the orbits and quality flags produced by the \Gaia{} pipeline. Could some black holes have slipped through this filter? And could the most compact systems, in which the star is whirled around its black hole in about a day, be the hardest of all to catch?\\

% Motivations/science context : astro, dormant, massive. 1-2 sentence for each all in one mini paragraph.
% Astrophysical motivation
Finding these objects matters because black holes in binaries carry the imprint of how massive stars evolve, how they interact with a companion, and how they end their lives in supernova explosions that can give the new black hole a natal kick  \citep{FormationBH}. The samples we know so far, X-ray binaries and gravitational-wave mergers, were selected precisely because they accrete or merge, and so give a biased view of the population \citep{XrayBlackCAT}.
% Dormant -> astrometry/RV
The vast majority of black holes should instead be dormant: detached, silent in X-rays, and detectable only through the motion they impose on their companion, on the sky or in radial velocity (RV), as first attempted from RV surveys \citep{thompson2018discovery}.
% Massive preferred
To be convincing, the unseen companion must be heavier than any neutron star, and too massive to be a normal star hiding in the glare of the visible one; the \Gaia{} Collaboration formalizes this as $M_2 > 5\,\Msun$ and $M_2 > 2M_1$ \citep{GaiaBH26}.\\

% Gaia DR4
For such a search, \Gaia{} DR4 \citep{GaiaMission, GaiaDR4} is a remarkable resource. It follows every bright star over 5.5 years, twice the span of DR3, and for the first time releases the individual measurements behind its orbits: the epoch astrometry, the epoch RVs, and the spectra themselves. The Collaboration has already used it to identify 26 high-confidence dormant black hole binaries, 23 of them new \citep{GaiaBH26}, and further black holes have been found around massive OB stars \citep{DR4BHofOB, DR4BHofOBcatalogue}.

% Blindspot
Any star whose measurements the pipeline rejects as unreliable is left without an orbit, regardless of the strength of the signal in its individual epochs. Short orbits push this to the extreme. The size of the orbit on the sky shrinks with the period ($a_0 \propto P^{2/3}$), so a black hole on a one-day orbit is seen mainly through the velocities of its companion. These change by hundreds of \kms{} from one visit to the next, exactly the regime in which the automatic RV pipeline can reject the measurements, invalidate the mean velocity, and publish no orbit at all. Such systems are also expected to be rare: fewer than one in $10^5$ solar-type stars hosts a black hole on an orbit shorter than about 3~d \citep{FewLowPeriodBH}. The pipeline did recover one, \Gaia{} BH4 at 1.88~d \citep{GaiaBH26}, but it remains the only DR4 black hole on such a short orbit.\\

% Our hunt findings
We therefore went back to the epoch data themselves, ignoring the validity flags, and measured the velocities directly from the spectra (Section~\ref{sec:search}). In this contribution we report eleven detections of dormant black hole binaries, some of them absent from the \Gaia{} catalogues. We focus on the most striking one, BH27 (\Gaia{} DR4 4477619404565816448) which we dub Djoua: a dark companion of about $9\,\Msun$, orbiting with a solar-type dwarf every 1.31~d, only 376~pc from the Sun. All 35 of its epoch velocities are flagged as invalid, so it has no published mean velocity and no orbit, and yet it has the shortest period known for a detached black hole binary.

We complement the \Gaia{} data with archival photometry from ZTF \citep{ZTF} and TESS \citep{TESS}.

Section~\ref{sec:search} describes the search, Section~\ref{sec:BH27} the orbit, mass and nature of this system, Section~\ref{sec:other_detections} the 10 further detections, and Section~\ref{sec:discussion} discusses what remains to be confirmed.

\section{Search}
\label{sec:search}

\begin{figure*}[t]
  \centering
  \includegraphics[width=0.9\hsize]{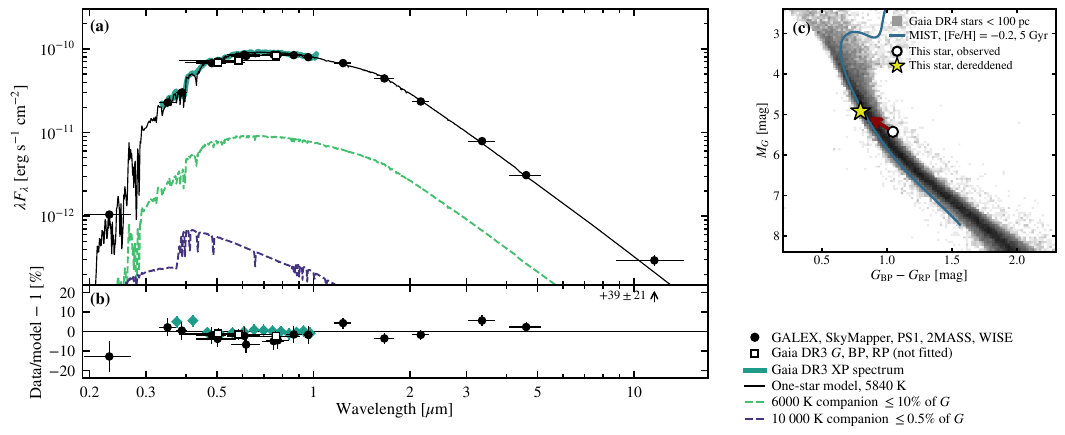}
  \caption{\textbf{A single normal star of $\sim$5840~K explains all the light of the Djoua system (BH27).}
\textit{(a)} Spectral energy distribution of Gaia DR4 4477619404565816448: broadband photometry (GALEX, SkyMapper, Pan-STARRS, 2MASS, WISE; horizontal bars show the filter widths), the Gaia DR3 XP spectrum, and the best one-star model. Gaia DR3 $G$, BP, and RP are shown but not fitted. Dashed curves: the largest companion the data allow.
\textit{(b)} Residuals from the one-star model; the arrow marks WISE W3, off scale.
\textit{(c)} Color--magnitude diagram: the star before (circle) and after (star symbol) removing extinction, a MIST isochrone, and Gaia DR4 stars within 100~pc (gray).}
  \label{fig:sed_mr48}
\end{figure*}

\subsection{Data and orbit fits}
\label{subsec:selection}

We search every star for which the \Gaia{} Collaboration publicly released epoch (per-transit) data, without preselecting targets. The release contains two such data sets: epoch astrometry for the ``golden sample'' of stars brighter than $G = 16$ ($77{,}326{,}224$ sources), and epoch RVS spectra for stars brighter than $G_{\rm RVS} = 14$ ($35{,}482{,}820$ sources, of which $35{,}343{,}619$ also have epoch astrometry). DR4 also provides epoch radial velocities for $40{,}490{,}772$ sources. Our search is therefore limited to the golden $G < 16$ sample for astrometry and $G_{\rm RVS} < 14$ for spectra; fainter black holes cannot be found with the public epoch data.

We process all the spectra and consider all the astrometry, regardless of \Gaia's validity flags, the outlier probability, or the mean RV. \Gaia{} invalidates exactly the stars with wobbling velocities, so cutting on them would have removed the signal. We fit orbits to every star with each data set that exists for it, searching periods from 0.2~d  up to three times the baseline of the data (about 5.5~yr) the baseline of the data. The best solutions are then refined with a Markov chain Monte Carlo (MCMC) exploration, which gives posterior distributions for the period and the companion mass.

\subsection{Velocity reprocessing}
\label{subsec:reprocessing}

\Gaia{} flags the epoch velocities of wobbling stars as outliers and often publishes no mean velocity. In addition to the catalogue epoch velocities, we therefore measure velocities directly from the epoch RVS spectra, so that a candidate orbit does not depend on the pipeline's choices. We use two methods.\\

In the \textit{windowed} method, we cross-correlate each epoch spectrum with a PHOENIX template \citep{Phoenix} and keep the best match within $\pm300$~km~s$^{-1}$ of the star's trial orbital velocity. The window suppresses the \ion{Ca}{II} aliases near $\pm450$ and $\pm930$~km~s$^{-1}$ that dominate at low signal-to-noise ratio \citep{DR4rv}. On 101 stars with good catalogue velocities (4,510 epochs), the mean offset from \Gaia{} is $+0.3$~km~s$^{-1}$ and the scatter of constant stars matches the catalogue's at every signal-to-noise ratio.\\

In the \textit{joint spectral} method, we never reduce an epoch to a single velocity: the match likelihoods of all epochs, as functions of velocity, are combined into the likelihood of one Keplerian orbit (following \citealt{Zucker2003}). Ambiguous epochs are thereby down-weighted rather than forced onto a wrong velocity. This reaches fainter stars than fitting individual velocities, because many low-signal spectra add up coherently along the orbit. For stars with epoch astrometry, we also fit astrometry and spectra jointly for a dark companion.\\

We cross-correlate each epoch spectrum over the full RVS band (846 to 870~nm, which includes the \ion{Ca}{2} triplet and the hydrogen Paschen lines) with a cold or a hot template, chosen from the \Gaia{} $G_{\rm BP}-G_{\rm RP}$ color. Pixels with invalid fluxes or uncertainties are excluded, and positive excursions above five times the pixel uncertainty over the median flux are rejected, while negative ones are kept so as not to remove absorption lines. The remaining pixels are weighted by inverse variance, with no rejection based on agreement with the orbit. Each epoch velocity is then labeled secure or ambiguous independently of the orbit.\footnote{Secure: spectral lines detected ($\Delta\chi^2 > 25$ relative to a featureless continuum) and a best velocity exceeding any alternative more than $100$~km~s$^{-1}$ away by $\Delta\chi^2 > 9$. Ambiguous: otherwise, because the lines are weak or competing velocity solutions exist, for example through a misidentified \ion{Ca}{2} line.} The joint fit with the astrometry keeps all epochs, evaluating the spectral likelihood at the velocity predicted by the orbit, so that inconclusive spectra can add up. The velocity-only search uses the secure velocities.

\begin{figure*}[t]
  \centering
  \includegraphics[width=1.\hsize]{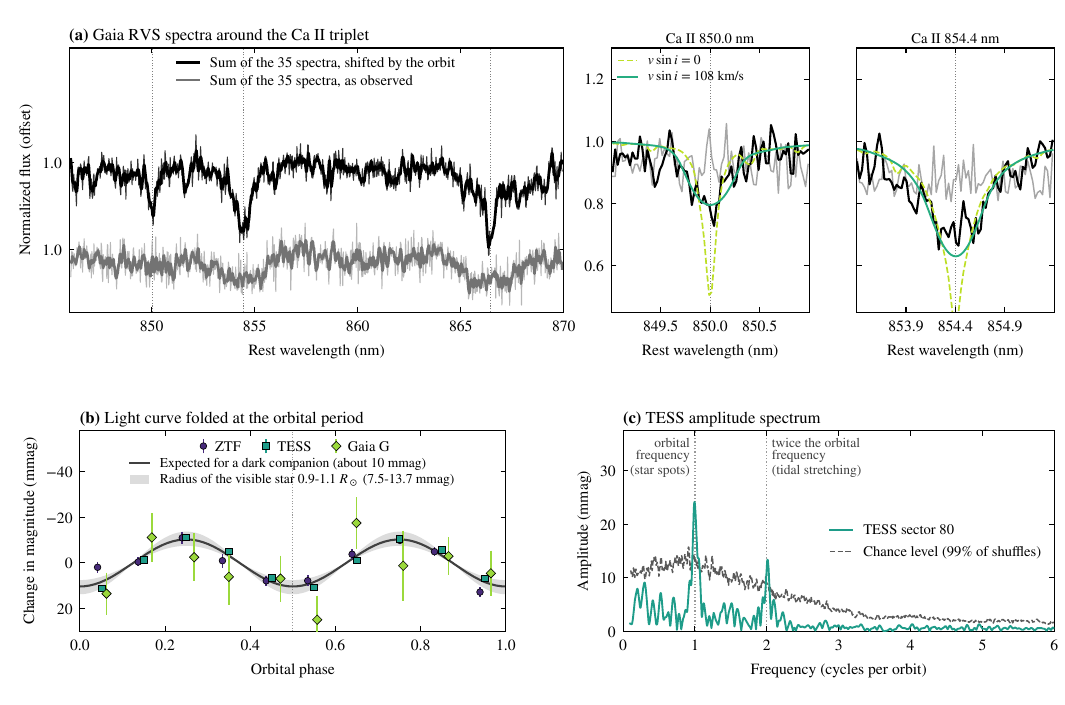}
\caption{\textbf{The companion of the Djoua system (BH27) gives off no light, yet its gravity stretches the visible star.}
\textit{(a)} \Gaia{} RVS spectra around the \ion{Ca}{II} triplet, summed over the 35 epochs; in the zooms, models with projected rotation speeds $v\sin i = 0$ and 108~\kms{} are overlaid.
\textit{(b)} Photometry folded at the orbital period, with the two minima per orbit expected for a dark companion (curve, about 10~mmag from the tidal-distortion formula of \cite{TidalDistorsionFormula} for a $9.2\,\Msun$ companion and band, visible-star radius 0.9--1.1~$R_\odot$).
\textit{(c)} TESS amplitude spectrum: star spots at the orbital frequency and the tidal signal at twice that frequency; the dashed line is the level exceeded in 1\% of shuffled light curves.}
\label{fig:dark}
\end{figure*}

\subsection{Candidate selection}
\label{subsec:channels}

Our selection proceeds in three steps. First, we fit orbits to the 77~million stars with epoch astrometry and the 40~million with epoch RVs. An orbit is deemed significant when its false-alarm probability, the fraction of orbit-free stars that would appear as significant by chance, falls below a threshold. Orbit-free stars are represented by copies of the data with shuffled epochs, and the thresholds are calibrated on 5.5~million such copies and 11.7~million injected orbits.

Second, we require independent detections to agree on the period. Three combinations produced the systems presented here: the \Gaia{} epoch RVs together with our own velocities measured from the spectra (\textit{Channel~1}), an astrometric orbit together with an RV orbit (\textit{Channel~2}), and a single, highly significant astrometric orbit (\textit{Channel~3}). This leaves 17,242 stars.\\

Third, we reject likely impostors, using the \Gaia{} variability classes, the epoch photometry, and the consistency between the two data sets. We remove pulsating stars whose classified period matches the orbit, and eclipsing binaries, identified from the \Gaia{} eclipsing class or from dips deeper than 0.1~mag in the epoch photometry. We also remove stars whose photometric modulation at the orbital period exceeds what tidal distortion by a dark companion can produce, which flags close luminous binaries, as well as periods at scanning-law values (e.g., 91~d) unless a second data set confirms them. Since a dark companion adds no light, the photocenter must trace the visible star alone: we remove stars whose photocenter orbit is more than 1.6 or less than 0.6 times the size predicted from the RV orbit, or whose RV amplitude contradicts the astrometric orbit. We further reject highly eccentric orbits ($e > 0.8$) supported by only one or two epochs. Finally, we require the lower bound on the companion mass to exceed both $3\,\Msun$ and the mass of the visible star, using the parallax fitted jointly with the orbit, since the catalogue parallax of a star on a long orbit is biased.\\

We reconstructed two-dimensional residual-light maps by subtracting an empirical model of the primary source from the individual {\it Gaia} Sky Mapper and Astrometric Field epoch windows. These maps were visually inspected for all remaining candidates to ensure no nearby uncatalogued companion could be affecting the astrometry.\\

Applied as strict cuts, these criteria recover all 17 of the 26 \Gaia{} black holes \citep{GaiaBH26} that are in the golden sample, none of the systems refuted by \Gaia{}, and a single new system: BH27, presented in Section~\ref{sec:BH27}, which appears in none of the Collaboration's tables of confirmed, candidate and refuted black holes, nor in its non-single-star orbit tables. 

An orbit like that of the new system is recovered in 93\% of injections from the \Gaia{} velocities and in 100\% from ours\footnote{Injections of a synthetic orbit with the period and amplitude of the new system into simulated noise at the real epochs. Failures come from outlying or aliased Gaia velocities, for our velocities, aliased epochs are removed by a quality flag.}. The pipeline also goes beyond \Gaia's own solutions: BH22 is recovered from velocities alone, with a period of 104.1~d from the \Gaia{} epoch velocities and 104.2~d from ours, against 104.2~d published. \Gaia{} flags 39 of its 41 epoch velocities as invalid, so the consortium had to solve this system from astrometry alone, whereas our velocities from the spectra recover it directly. It is the only astrometric-orbit black hole that the public velocities recover. 

Strict cuts, however, can also reject genuine black holes, for instance through a spurious eclipse-like dip or a noisy photocenter size. We therefore relaxed them, using the same criteria to rank the 17,242 stars rather than to reject them, and inspected the best-ranked systems visually. This yielded ten further candidates (Section~\ref{sec:other_detections}).

\begin{figure*}[t]
  \centering
  \includegraphics[width=1.\hsize]{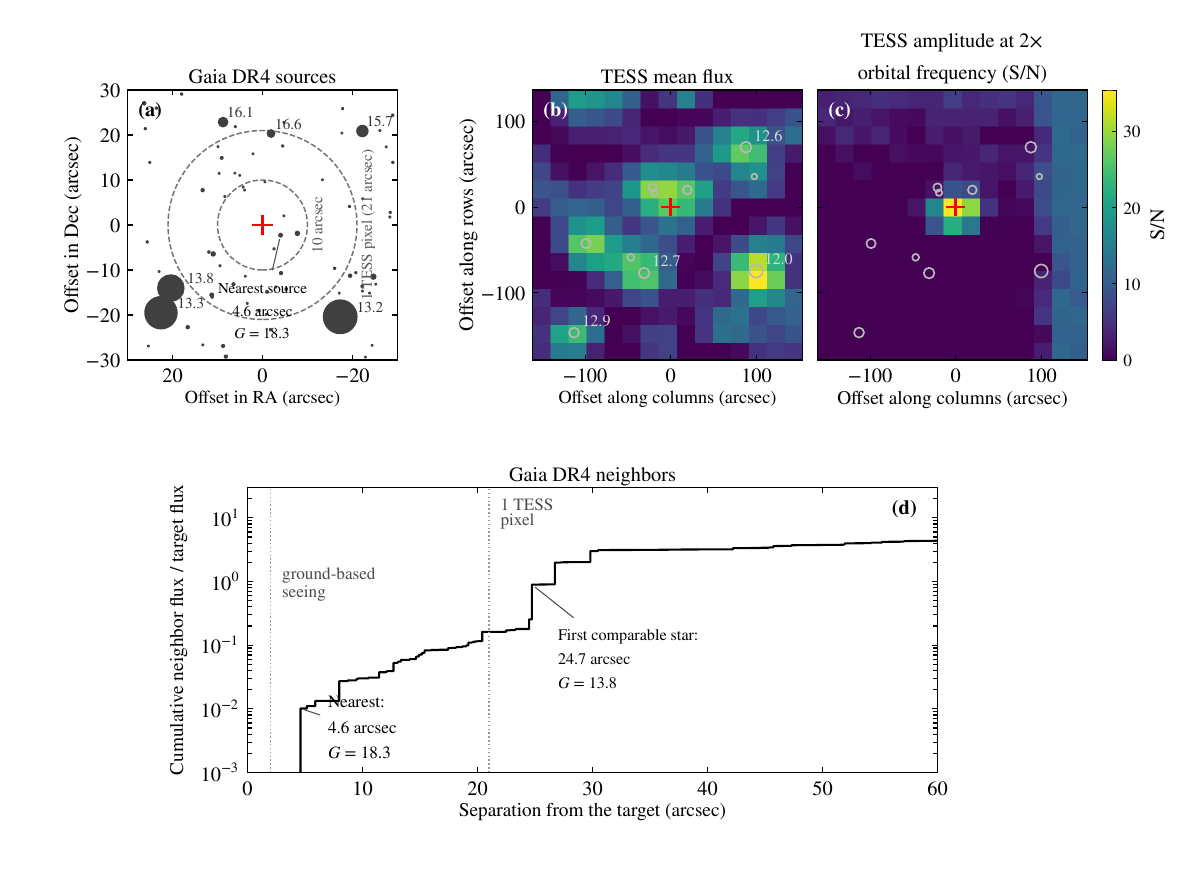}
\caption{\textbf{The tidal signal arises on the target, not on its neighbors.}
\textit{(a)} \Gaia{} DR4 sources within 30~arcsec of the target (symbol area proportional to flux; circles mark 10~arcsec and one TESS pixel, 21~arcsec).
\textit{(b)} TESS sector 80 cutout, mean flux, with the target (red cross) and neighboring \Gaia{} sources (gray circles; larger means brighter; numbers give the $G$ magnitude).
\textit{(c)} Amplitude at twice the orbital frequency in each pixel (S/N), peaking on the target.
\textit{(d)} Cumulative flux of the \Gaia{} DR4 neighbors relative to the target: within a few arcsec the star is isolated, so \Gaia{} and ZTF photometry are not contaminated, whereas one TESS pixel (21~arcsec) is not.}
\label{fig:tess_pixels}
\end{figure*}

\section{BH27: The Djoua System}
\label{sec:BH27}

\subsection{One orbit seen twice}

\Gaia{} DR4 4477619404565816448 ($G = 13.3$, 376~pc) looks unremarkable in the catalogue: it has no mean velocity, no orbital solution, and all 35 of its epoch velocities are flagged as invalid. The Gaia pipeline rejected the match between the star and its template as a whole (the flag is set for the source, hence on every epoch), and its outlier criterion marks individual velocities as well. The orbital motion, which spans $\pm380$~\kms, smears the mean spectrum\footnote{Here, stacking the 35 epoch spectra without correcting for the orbit reduces the depth of the \ion{Ca}{II} lines by a factor of seven, so that a narrow-line template cannot match it.}. The star fails the pipeline's checks precisely because it is wobbling. This is the situation that our search, which ignores the flags, is designed for.

The orbit shows up independently in the velocities (\textit{channel 1}) and in the epoch astrometry (\textit{channel 2}), which both peak at the same period (Figure~\ref{fig:orbit}). We therefore fit a single Keplerian orbit to the two data sets together, as done for previously proposed black hole hosts with DR4 epoch data \citep{DR4BH14revisited}. Because \Gaia{} flags all the velocities, we keep them all and let a mixture model down-weight the discrepant ones instead of selecting epochs by hand.\\

We applied both of our velocity methods (Section~\ref{subsec:reprocessing}) to the 35 epoch spectra of this star. The \Gaia{} velocities and our joint spectral velocities follow the same curve (Figure~\ref{fig:orbit}), and the joint spectral method, which never reduces an epoch to one velocity, gives the strongest detection: the preference for an orbit over a constant velocity is $\Delta\ln L = 125$, against 59 for the \Gaia{} velocities and 44 for our windowed ones.

The solution is listed in Table~\ref{tab:systems} (App. \ref{app:systems}). The visible star moves on a nearly circular, almost edge-on orbit with a period of 1.31~d, which we follow over about 1\,450 cycles, and a velocity semi-amplitude of about 380~\kms: every 31.5 hours it swings back and forth over a range of 770~\kms. The joint fit assumes that the companion contributes no light, an assumption we test in sub-section~\ref{subsec:dark}.

\subsection{A companion of about ten solar masses}

The velocities alone set a firm lower limit on the companion mass. The mass function, $f(M) = 7.6 \pm 0.7\,\Msun$, depends neither on the inclination nor on the mass of the visible star, and already exceeds the maximum mass of a neutron star. Because the astrometry shows the orbit nearly edge-on, the true mass is only slightly higher:
\begin{equation}
M_2 = 9.4^{+0.8}_{-0.7}\,(\mathrm{stat.}) \pm 0.8\,(\mathrm{syst.})\,\Msun .
\end{equation}
The systematic term is dominated by the choice of radial-velocity epochs\footnote{We refit the orbit under alternative choices (which velocity epochs are kept, eccentricity fixed to zero, one scan direction or one year of \Gaia{} data removed, and the parallax zero point) and add in quadrature the largest shift of $M_2$ in each group. The choice of epochs contributes $0.7\,\Msun$ of the total.}. A main-sequence star of this mass would be far brighter than the visible one, which we show in Section~\ref{subsec:dark} is excluded.

The system is remarkably compact. The two bodies are only about $11\,R_\odot$ apart, seven times closer than Mercury is to the Sun, yet the visible star fills only about 40\% of its Roche lobe: the system is detached, with no ongoing mass transfer. Its period is shorter than that of any of the 26 black holes confirmed by \Gaia{} \citep{GaiaBH26}, whose closest analog is \Gaia~BH4, a solar-type star orbiting a black hole every 1.88~d. The system presented here has a shorter period and lies at about half the distance.

\subsection{An ordinary visible star}
\label{sec:star}

The visible component is a solar-type main-sequence star. A single stellar atmosphere reproduces its light from the ultraviolet to the mid-infrared (Figure~\ref{fig:sed_mr48}), with $T_{\rm eff} \approx 5840$~K, and isochrones give $M_1 = 0.9 \pm 0.1\,\Msun$. Its metallicity is close to solar: we measure $[\mathrm{M/H}] = +0.1 \pm 0.25$ from the \ion{Ca}{2} triplet and the other lines of the 24 cleanest \Gaia{} spectra and $-0.2 \pm 0.1$ from the fit to the spectral energy distribution, and the catalogue values from the low-resolution \Gaia{} spectra range from $-0.4$ to $0.0$. No high-resolution spectrum exists yet, and given the peculiar environment of this star these values should be taken with caution. The black-hole mass depends only weakly on the metallicity: changing it moves $M_2$ by less than $0.3\,\Msun$.

The systemic velocity and the astrometry place the system on a nearly circular orbit close to the Galactic plane, with a peculiar velocity of only about 15~\kms{} and a maximum height of 60~pc, typical of the thin disk \citep{bland2016galaxy}. Whatever formed the black hole did not leave the binary on an unusual Galactic orbit, which suggests at most a modest natal kick.

\subsection{Is the companion dark?}
\label{subsec:dark}

% INTRO: why a mass above the neutron-star limit is not enough (impostor classes of BH1, BH2, BH3 and the DR4 consortium paper)
An unseen massive companion is not, on its own, evidence for a black hole. Several systems once proposed as dormant black holes turned out to hide ordinary stars: a luminous companion drowned in the glare of a brighter partner, or an inner pair of stars that together mimic a single heavy object \citep{rivinius2020naked, bodensteiner2020hr, mazeh2020noBH, el2021stripped}. The \Gaia{} black holes BH1, BH2 and BH3 were accepted only after their companions were shown to be too massive to be neutron stars and too faint to be stars \citep{HansBHRed, GaiaBH3}. We hold our system to the same standard.\\

% ARG 1: the mass bar (two parts: above the maximum neutron-star mass, and above the consortium's bar)
\textit{The mass is too large for a neutron star.} The orbit fit gives the mass function, $f(M) = 7.6 \pm 0.7\,\Msun$, from the period and the velocity amplitude alone: it is a firm lower limit on the companion mass that depends neither on the inclination nor on the mass of the visible star. It exceeds the maximum mass of a neutron star, about $2$--$3\,\Msun$ \citep{NeutronStarMaxMass}.

With $M_1 = 0.9\,\Msun$, the resulting minimum companion mass of about $9\,\Msun$ also clears the bar adopted by the \Gaia{} Collaboration for dormant black holes ($M_{2,\min} > 5\,\Msun$ and $M_{2,\min} > 2M_1$ \citep{GaiaBH26}).\\

% ARG 2: no light from a star of this mass in the SED (Fig. SED) and in the spectra (Fig. dark a)
\textit{No star of this mass is seen.} A main-sequence star of $9\,\Msun$ would outshine the visible one by a factor of hundreds, yet a single stellar atmosphere reproduces the whole spectral energy distribution (Figure~\ref{fig:sed_mr48}).

The spectra agree: once each epoch is shifted by the orbit, the summed \ion{Ca}{II} lines sit at the predicted wavelengths (Figure~\ref{fig:dark}a), and no second set of lines is apparent.\\

% ARG 3: photocenter test (a0/a1 consistency: BH3 paper, flux ratio compatible with zero)
\textit{The astrometry sees no companion light.} Light from the companion would pull the photocenter toward the center of mass and shrink its orbit, while for a dark companion the photocenter follows the visible star alone \citep{GaiaBH3}. The size of the photocenter orbit relative to that predicted by the velocities is $1.08$ (1.00--1.16), as expected for a dark companion.\footnote{The photocenter orbit measured by the astrometry, converted to au with the parallax, divided by the orbit of the visible star predicted by the velocities. The ratio is 1 for a dark companion and lower when the companion adds light; values above 1 reflect measurement errors.} The star is also isolated: all \Gaia{} neighbors within 10\arcsec{} add together only 3\% of its flux (Figure~\ref{fig:tess_pixels}a,d), so the orbit does not come from a blend in a crowded field such as a globular cluster.\\

% ARG 4: photometry: ellipsoidal variation as expected (Morris & Naftilan 1993) and no eclipses (Fig. dark b, c)
\textit{The light curve behaves as for a dark companion.} A massive companion stretches the visible star, which then appears fainter twice per orbit, at the conjunctions, by about 10~mmag \citep{TidalDistorsionFormula}; star spots add modulation at the orbital frequency and at twice it. ZTF, TESS and \Gaia{} $G$ all show the tidal signal, with amplitudes of $10 \pm 1$, $12 \pm 4$ and $16 \pm 5$~mmag at the expected phase (Figure~\ref{fig:dark}b). Neighboring stars do not contaminate the \Gaia{} and ZTF photometry (all \Gaia{} sources within 10\arcsec{} add together 3\% of the star's flux), whereas a TESS pixel is 21\arcsec{} wide: the star supplies only about 30\% of the light in its aperture, so we correct the TESS amplitude for crowding,\footnote{We model every \Gaia{} source within 72\arcsec{} as a Gaussian point-spread function scaled to its flux, and divide the amplitude by the target's share of the summed light in our aperture (about 0.3).} and the pixel map shows that the signal peaks on the star itself (Figure~\ref{fig:tess_pixels}c). ZTF, which covers 7.5 years, gives the most precise measurement, whereas the 26 days of TESS are too short for the evolving star spots to average out (Figure~\ref{fig:dark}c).

On this nearly edge-on orbit ($i \approx 96^\circ$), a luminous companion would periodically pass in front of the visible star, or behind it, and dim the combined light, whereas a black hole blocks none. We see no such dip in TESS at either conjunction (limit 3~mmag)\footnote{After subtracting the first three harmonics of the orbital period, which absorb the spot and tidal signals, the mean TESS residual within about an hour of each conjunction (orbital phases 0 and 0.5), comparable to the time a point-like body takes to cross the star, corrected for crowding, is $-0.2 \pm 1.0$ and $-0.2 \pm 0.9$~mmag, so a dip deeper than 3~mmag ($3\sigma$) is excluded.}, nor in the 91 \Gaia{} $G$ epochs (residuals of $0 \pm 7$~mmag), which would have sampled an eclipse with near certainty.\\

% ARG 5: usual impostors, one line each (F.1.8) + quiescence (X-ray, radio)
\textit{The usual impostors fail.} If both stars of an inner pair are on the main sequence, a hierarchical triple needs at least $4\,\Msun$ each to account for the mass function, hundreds of times brighter than the star we see.

The visible star, with a radius of $0.9\,R_\odot$ from its spectral energy distribution, fills only about 40\% of its Roche lobe \citep{RocheLobesRadii}, so the system is detached and not a contact binary.

No X-ray (ROSAT \citep{ROSAT,ROSAT2}) or radio (NVSS \citep{NVSS}) counterpart lies within 30\arcsec{}, so there is no sign of accretion, although these surveys are too shallow to exclude a quiescent accreting black hole.

\section{Ten Further Detections}
\label{sec:other_detections}

\begin{figure*}[h!]
  \centering
  \includegraphics[width=0.95\hsize]{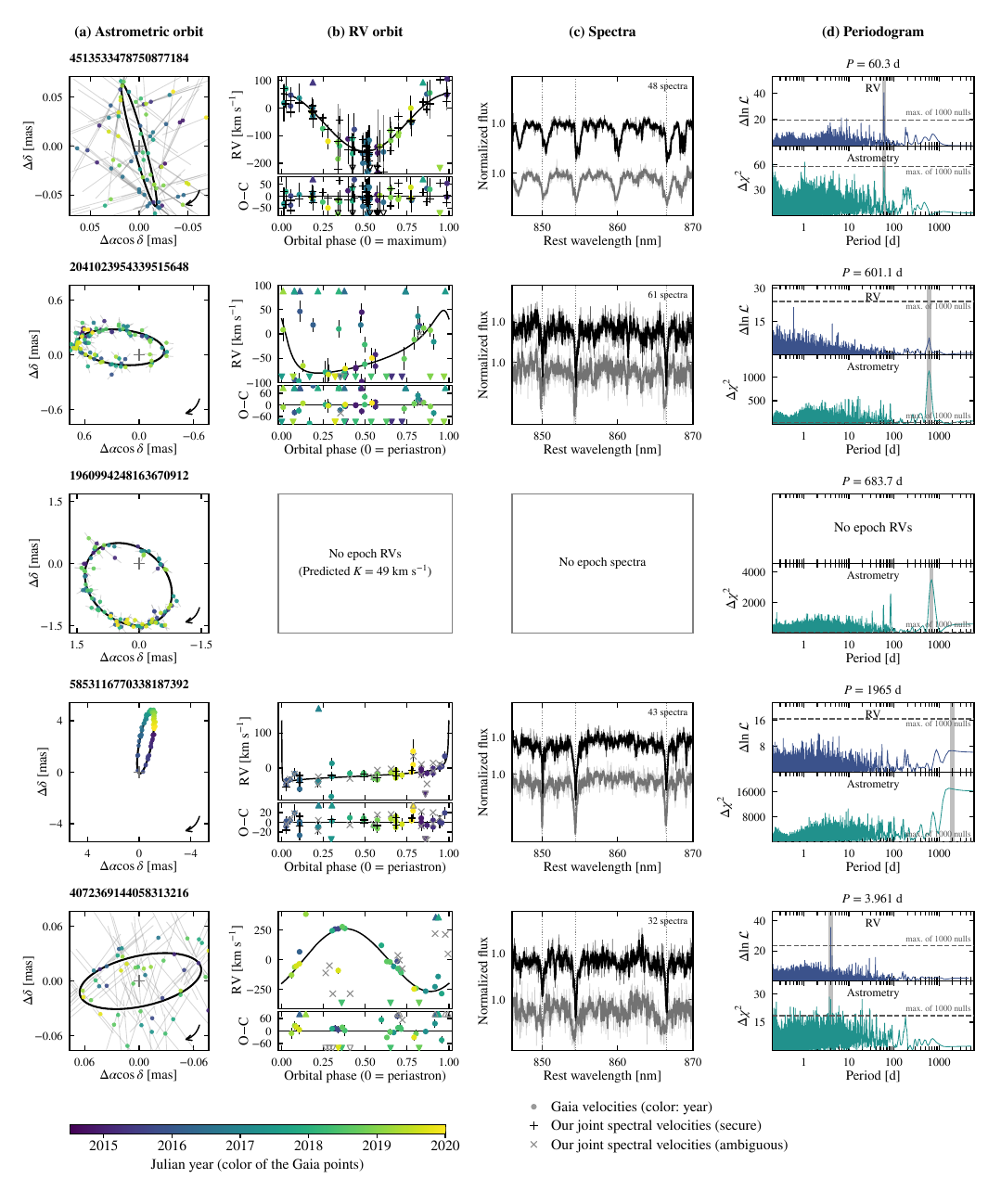}
\caption{\textbf{Epoch astrometry, velocities and spectra of the first five other detections (Gaia source identifiers in the first column).}
The orbit shown is a joint fit of the epoch astrometry and, where available, the velocities or spectra. \textit{(a)} Astrometric orbit on the sky. \textit{(b)} Radial velocities against orbital phase, with residuals (O$-$C). \textit{(c)} Sum of the epoch spectra around the Ca\,\textsc{ii} triplet, shifted by the orbit (black) and as observed (gray). \textit{(d)} Velocity and astrometric periodograms; the gray band marks the orbital period and the dashed lines the highest peaks in 1000 shuffled realizations. Triangles at the upper or lower edge of the left panels mark velocities that fall above or below the plotted range. Empty panels: no data. For Gaia DR4 4513533478750877184, a hot star in which the hydrogen Paschen lines are more prominent than the Ca II triplet, the velocities in panel (b) were measured from the Paschen lines alone and the curve is the corresponding circular orbit.}
\label{fig:finalists_1}
\end{figure*}

\begin{figure*}[h!]
  \centering
  \includegraphics[width=0.95\hsize]{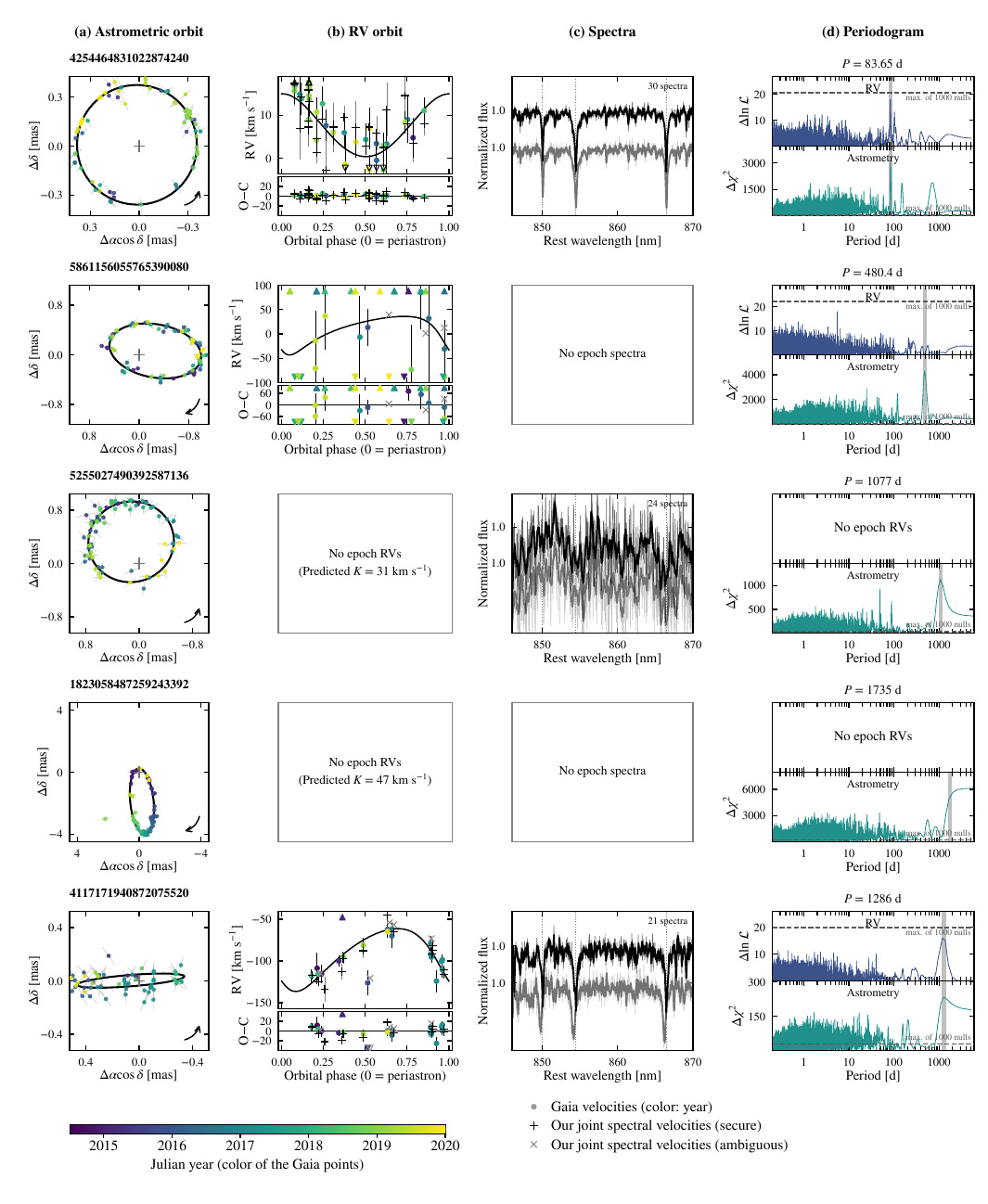}
\caption{\textbf{Epoch astrometry, velocities and spectra of the remaining five other detections (Gaia source identifiers in the first column).}
The orbit shown is a joint fit of the epoch astrometry and, where available, the velocities or spectra. \textit{(a)} Astrometric orbit on the sky. \textit{(b)} Radial velocities against orbital phase, with residuals (O$-$C). \textit{(c)} Sum of the epoch spectra around the Ca\,\textsc{ii} triplet, shifted by the orbit (black) and as observed (gray). \textit{(d)} Velocity and astrometric periodograms; the gray band marks the orbital period and the dashed lines the highest peaks in 1000 shuffled realizations. Triangles at the upper or lower edge of the left panels mark velocities that fall above or below the plotted range. Empty panels: no data.}
\label{fig:finalists_2}
\end{figure*}

\begin{figure*}[h!]
  \centering
  \includegraphics[width=0.9\hsize]{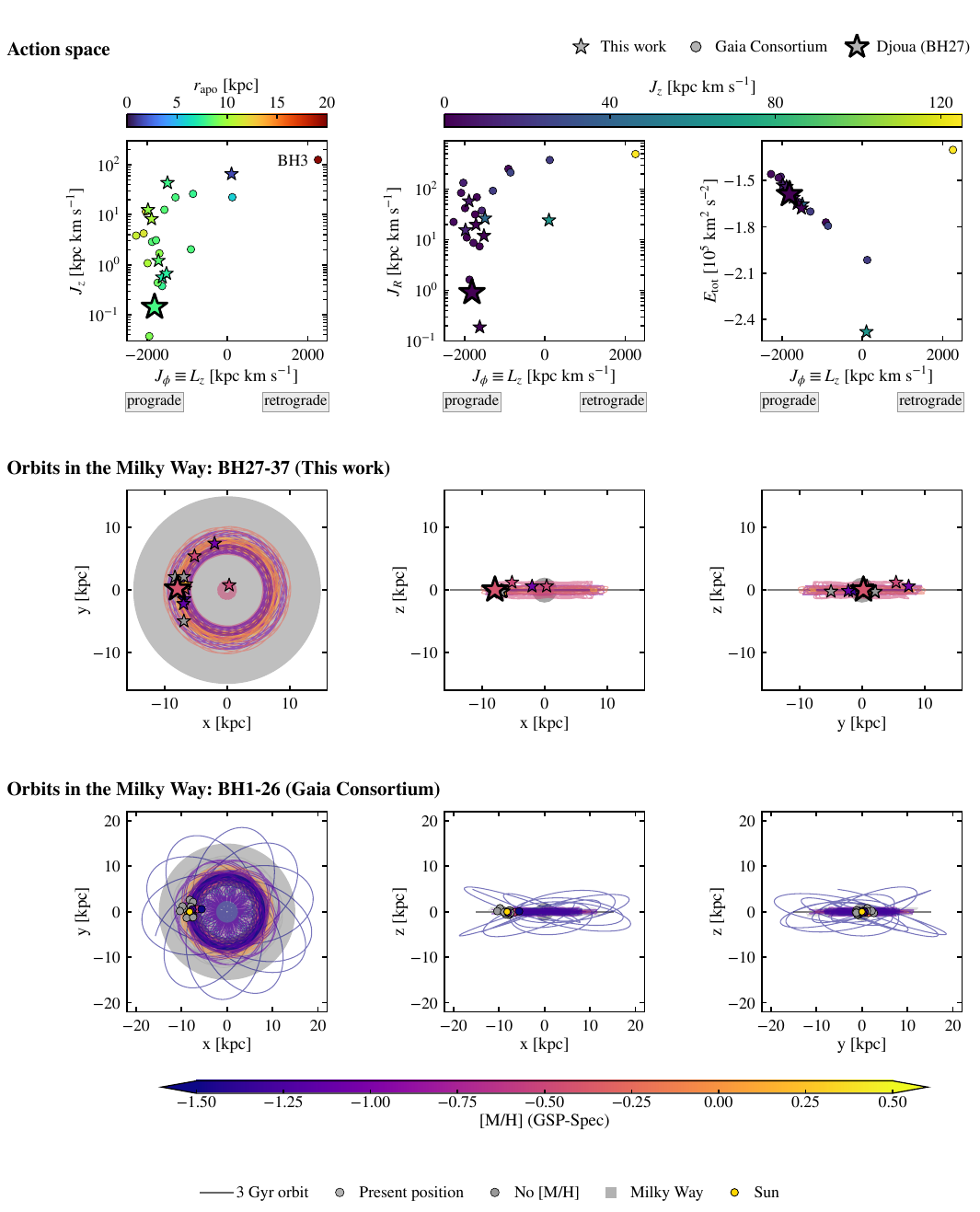}
\caption{\textbf{Most of the systems follow prograde, disk-like orbits, with three exceptions.} \textit{Action space:} the azimuthal action $J_\phi \equiv L_z$ against the vertical action $J_z$ (colored by apocenter), the radial action $J_R$ and the total energy (both colored by $J_z$), for the systems of this work (stars) and the consortium black holes (circles) that have a systemic velocity. \textit{Orbits in the Milky Way:} 3~Gyr orbit integrations projected on the $x$--$y$, $x$--$z$ and $y$--$z$ planes for the systems of this work (middle row) and the consortium black holes (bottom row), colored by the spectroscopic metallicity where it exists (gray otherwise). Systems without a systemic velocity are shown at their present position only.}
\label{fig:actions}
\end{figure*} 

The search of Section~\ref{sec:search} returned ten further systems whose orbits imply an unseen companion above $4\,\Msun$. Two were found in the velocity-only channel (channel 1: 4513533478750877184 and 4072369144058313216), one in the combined astrometry and velocity fit (channel 2: 4117171940872075520), and the other seven from astrometry alone (channel 3).

\subsection{Orbits and Evidence for a Dark Companion}
\label{subsec:systems}

Their orbits are shown in Figures~\ref{fig:finalists_1} and~\ref{fig:finalists_2} and their parameters are given in Table~\ref{tab:systems} (App. \ref{app:systems}).

All ten systems show a significant orbital signal, but the strength of the evidence that the companion is dark varies from system to system. For each of them we summarize its notable properties, the evidence that the companion is dark, and the observations that would settle the question.\\

\textit{4513533478750877184} is a spectroscopic discovery with a 60.27-day orbit ($K \approx 104$ km\,s$^{-1}$) whose half-period light variation is the signature expected for a tidally distorted star. For a solar-mass primary its mass function requires a companion of at least $10\,\Msun$, and a main-sequence star of that mass is disfavored by the SED at $2.6\sigma$, produces no eclipses in the folded \Gaia{} photometry and leaves no second set of lines in the red spectra, so a dark companion is the favored interpretation. Because the visible star is a luminous, distant (9.7~kpc) giant, its mass remains uncertain ($M_2 \approx 11\,\Msun$ for $M_1 = 1\,\Msun$ and 13--18\,$\Msun$ for $M_1 = 5$--$7\,\Msun$), and a blue or ultraviolet spectrum, which would reveal the lines of a hot companion moving in antiphase ($K_2 \approx 40$--$50$ km\,s$^{-1}$), would provide a last decisive check.

\textit{2041023954339515648} is a red-clump giant at 6~kpc on a clean 601.1-day astrometric orbit with $e = 0.54$. Summed along the orbit, its 61 epoch spectra recover $K = 60 \pm 4$ km\,s$^{-1}$, against 64 km\,s$^{-1}$ predicted for a dark companion, and none of 1000 shuffled sets does as well. A main-sequence star of the inferred mass ($M_2 \approx 14\,\Msun$) would outshine the giant, so the companion is dark, and two or three ground-based velocities would add an independent confirmation of the orbit.

\textit{1960994248163670912} has the largest photocenter motion of the sample ($a_0 = 1.45$ mas), on a robust 683.7-day orbit, and a main-sequence companion of the inferred mass ($M_2 \approx 10\,\Msun$) is excluded by the brightness of the system. At $G = 15.9$ it has neither usable velocities nor spectra, and the mass rests on the parallax of the orbit fit, which differs by $5\sigma$ from the single-star catalog value. The next \Gaia{} release and a few ground-based velocities ($K \approx 50$ km\,s$^{-1}$) would settle both the distance and the orbit.

\textit{5853116770338187392} is a red giant at 2~kpc whose very eccentric ($e \approx 0.96$) astrometric orbit is detected at high significance, with a period near 1965 days and 0.94 cycle observed so far. The period and mass ($M_2 \approx 7.5\,\Msun$) therefore depend on the orbit closing as predicted, and the epoch spectra show no second light. A few well-timed velocities near periastron, where the predicted swing is large, or the longer baseline of the next release would confirm the orbit.

\textit{4072369144058313216} is a second short-period system, similar to 4477619404565816448, with a 3.961-day orbit around a late F star and $K \approx 263$ km\,s$^{-1}$. The orbit is detected in the epoch spectra at a level that no shuffled set reaches and is confirmed by the half-period ellipsoidal and beaming variations seen in \Gaia{} and ZTF photometry. The SED is that of a single star with no excess, so a companion of $11\,\Msun$ ($13\,\Msun$ for $M_1 = 1.5\,\Msun$) would be seen if it shone, and, given the enormous velocity swing, two ground-based velocities would confirm the orbit within a single night of observation. \\

\textit{4254464831022874240} is a red giant at 1.9~kpc whose 83.65-day orbit is detected in both the astrometry and the velocities, which agree on the period. The dark-companion interpretation ($M_2 \approx 8\,\Msun$) requires the orbit to be nearly face-on ($i \approx 5^\circ$, with an a priori probability of about 0.4\%), which gives the small predicted $K \approx 7$ km\,s$^{-1}$ that the velocities follow, whereas a published astrometric solution at $i \approx 25^\circ$ is refuted by them. About 15 velocities with errors below 1 km\,s$^{-1}$ would test this directly.

\textit{5861156055765390080} is an A/F star on a clean 480.4-day astrometric orbit, whose velocities are too noisy to be useful. Its mass ($M_2 \approx 6.4\,\Msun$) depends on the parallax and falls to about $3\,\Msun$ with the catalog value, but a neighbor at $1.5''$ has the parallax of the orbit fit, which supports it. Because this neighbor also contaminates the SED, ground-based velocities ($K \approx 40$ km\,s$^{-1}$) are the best way to confirm the orbit.

\textit{5255027490392587136} is a faint ($G = 15.7$), reddened A-type star, identified by the strong hydrogen Balmer lines in its XP spectrum, on a 1077-day astrometric orbit, and it shows a coherent 0.159-day pulsation, typical of $\delta$~Scuti variables, in every TESS sector. A main-sequence companion of $10\,\Msun$ would be several times brighter than the whole system, so a luminous companion is excluded provided that the parallax of the orbit fit, which differs by $3\sigma$ from the single-star catalog value, is correct. {Given that the star is hot with broad lines ($K \approx 30$ km\,s$^{-1}$), this system will probably require high signal to noise follow-up spectra.}

\textit{1823058487259243392} is a faint star with a very large photocenter motion ($a_0 \approx 2$ mas) on a very eccentric ($e \approx 0.9$) astrometric orbit of about 1735 days, of which only one cycle is covered, so its period and mass ($M_2 \approx 8\,\Msun$) are still tentative. A neighbor also contributes about 15\% of the light. The longer baseline of the next release will show whether the orbit closes and will secure the mass.

\textit{4117171940872075520} is a luminous cool giant ($M_G = -2.5$) on a 1300-day orbit seen both as a velocity sinusoid ($K \approx 30$ km\,s$^{-1}$) and as an astrometric orbit, and its mass function alone, independent of the parallax, requires $M_2 > 4\,\Msun$ ($M_2 \approx 4.4\,\Msun$ for $M_1 = 1\,\Msun$). {Interestingly, both \Gaia{} and TESS photometry reveal an additional 0.5513-day modulation. This beating is stronger in the blue, which is suggestive of an unresolved variable source. Yet the astrometric orbit remains strongly significant after accounting for photocenter shifts correlated with this variability ($\Delta\chi^2=125$). We explored hierarchical configurations in which the massive companion is replaced by a close stellar pair. Although approximate dynamical solutions exist, if we assume that the member stars must be coeval, the configuration is disfavored by $\Delta\chi^2\simeq20$ relative to the dark-companion solution. We therefore retain this system as a particularly interesting black-hole candidate, for which blue spectroscopy and improved distance constraints could discriminate between the competing interpretations.}

\subsection{Where They Live: Galactic Orbits and Metallicities}
\label{subsec:population}

We computed actions and orbits for the 24 black holes with a measured systemic velocity, from our sample (BH27--37) and from the \Gaia{} consortium (BH1--26, \citep{GaiaBH26}), and compared them with the spectroscopic metallicities (Table~\ref{tab:population} (App. \ref{app:population}) and Figure~\ref{fig:actions}).

The large majority are on prograde, disk-like orbits. This includes Djoua (BH27), whose nearly circular orbit close to the Galactic plane shows no evidence of a large natal kick. Only three systems stand out. BH3 is a metal-poor halo star on a strongly retrograde orbit ($J_\phi = +2254$~kpc~km~s$^{-1}$). BH15 and BH37 have small positive $J_\phi$ ($+122$ and $+102$~kpc~km~s$^{-1}$, formally retrograde) but orbits confined to the inner Galaxy ($r_{\rm peri} \lesssim 0.5$~kpc and $r_{\rm apo} \lesssim 6$~kpc), so that their net rotation is close to zero, as expected for bulge-like orbits and not for a counter-rotating halo population. BH37 is not particularly metal-poor ($\mathrm{[M/H]} = -0.5$), which fits a bulge star better than a halo one. Its orbit is robust to the parallax and velocity uncertainties and is never a disk orbit, but a small doubt remains about the darkness of its companion.

The disky character of the sample is largely expected, since it is magnitude-limited and mostly within a few kpc of the Sun. A claim that black holes in binaries follow the disk would require a comparison with a mock population with the same selection, which we leave to future work. Finally, we note that our systems extend farther than those of the {\it Gaia} consortium, thanks to a selection that is better at handling the noisier data of more distant stars.

\section{Discussion and Conclusion}
\label{sec:discussion}

Djoua (BH27) is an exceptional system. At a distance of only 376~pc, it has the shortest orbital period of any detached black hole known to date (31.5~h), which corresponds to a separation of only 12 stellar radii. Its only close analog, BH4, lies at 0.77~kpc. The companion of the BH27 system, of about $9\,\Msun$, is dark and passes every test we could apply: its mass exceeds the neutron-star limit, no second light is detected in the spectra or the SED, no eclipses are seen, the photocenter motion is that of a dark companion, and there is no X-ray or radio counterpart. Finally, the orbital period and the tidal distortion of the visible star are both detected independently in TESS and ZTF photometry.\\

The system raises several questions. How did a black hole of this mass reach a 1.3-day orbit? The progenitor must have become a supergiant, so the companion either survived a common-envelope phase or escaped it, and the explosion did not unbind the system. Natal kicks of black holes in binaries are poorly constrained, and the nearly circular, thin-disk Galactic orbit of BH27 adds a case in favor of a weak kick \citep{FewLowPeriodBH}.

The star fills $\sim$ 40\% of its Roche lobe, so the system may become an X-ray binary in the future, whereas no X-ray emission is currently detected\footnote{ROSAT limit $L_X \lesssim 2\times10^{30}$~erg\,s$^{-1}$, from a typical all-sky survey flux limit of $10^{-13}$~erg\,cm$^{-2}$\,s$^{-1}$ at 376~pc.}.

It is also an excellent place to study relativistic effects: self-lensing is not expected at the best-fitting inclination and none is seen in the stacked TESS conjunctions ($-0.25 \pm 0.60$~ppt), but a more edge-on orbit, which the inclination uncertainty does not exclude, would brighten the star by about 3~mmag. Finally, ground-based follow-up is within easy reach, since the velocity swing of 770~km\,s$^{-1}$ in 16~hours can be measured with a few exposures on a 4-meter class telescope.

Several of the other systems of Section~\ref{sec:other_detections} warrant ground-based follow-up as well. A few spectroscopic observations, which require modest telescope time, would be sufficient to confirm their dark companions, and the longer baseline of the next \Gaia{} release will complete the orbits that are not yet fully covered.\\

With BH4, BH27 (Djoua) and BH32 from our sample, there are now three black holes with orbital periods below 4~days around solar-type stars, whereas \citet{FewLowPeriodBH}, using a TESS search for ellipsoidal variability, concluded that such short-period black hole companions to Sun-like stars are very rare, with an upper limit of about one in $10^5$ stars. 

A quantitative comparison requires the selection function of such searches, namely the recovery fraction of injected black hole orbits as a function of distance, orbital period and companion mass. This is a substantial undertaking, which we defer to future work, but it is essential for any inference on the population of black holes detected through their wobble. Deriving this selection function would be valuable for short periods, where it bears directly on the comparison above, and for all orbital periods and companion masses, in order to understand why no black hole of about $100\,\Msun$ or more has been found so far.\\

In the final stages of revision of this manuscript, \citet{BelokurovBHs} published six black hole binary candidates, five of which overlap with the additional systems of our sample (BH29, BH30, BH31, BH35, and BH36)\footnote{The sixth candidate of \citet{BelokurovBHs}, \Gaia{} DR4 1335844921954753024, is not in our sample. Our pipeline returned a preferred companion mass of $13.0\,\Msun$ for this star, but it was rejected in the processing because a low-mass solution could not be excluded at the imposed significance.} but not with our main detection, Djoua (BH27), whose 1.31-day orbital period is the shortest of all known Gaia black holes. It is reassuring that two independent methods yield very similar results. Their search relies on the epoch astrometry alone, whereas our pipeline also includes the radial velocities and the epoch spectra. This partly explains why we find Djoua and the other systems absent from their sample (BH28, BH32, BH33, BH34, and BH37), and makes the two approaches complementary.\\

In conclusion, deriving our own velocities from the epoch spectra was essential to the discovery of the Djoua system, since the \Gaia{} pipeline invalidated all of its epochs: the orbital motion makes its spectra mismatch the templates. Pipeline flags are not designed for the wobbling stars that are the targets of a search for dormant black holes. We therefore advocate analyses based directly on the spectra, which will be necessary to complete the census of such systems.

\begin{acknowledgements}

%RI and AS acknowledge funding from the European Research Council (ERC) under the European Unions Horizon 2020 research and innovation programme (grant agreement No. 834148).

The authors would like to acknowledge the High Performance Computing Center of the University of Strasbourg for supporting this work by providing scientific support and access to computing resources. Part of the computing resources were funded by the Equipex Equip@Meso project (Programme Investissements d'Avenir) and the CPER Alsacalcul/Big Data.

This work has made use of data from the European Space Agency (ESA) mission {\it Gaia} (\url{https://www.cosmos.esa.int/gaia}), processed by the {\it Gaia} Data Processing and Analysis Consortium (DPAC, \url{https://www.cosmos.esa.int/web/gaia/dpac/consortium}). Funding for the DPAC has been provided by national institutions, in particular the institutions participating in the {\it Gaia} Multilateral Agreement.

\end{acknowledgements}

\appendix

\section{Parameters of the eleven systems}
\label{app:systems}

Table~\ref{tab:systems} lists the orbital and stellar parameters of the eleven systems of this work, from the joint fits of their epoch astrometry and, where available, their velocities or spectra.

% System characteristics table: table* + \resizebox{\textwidth} (needs graphicx) + a math `array`. No deluxetable: works unchanged in AASTeX, A&A (aa.cls) and plain LaTeX.
% The machine-readable version is finalists_table.csv. Missing values are \cdots.
\begin{table*}
\caption{\textbf{Characteristics of the eleven systems.} Orbital parameters and masses are from a joint fit of the epoch astrometry and, where available, the velocities or epoch spectra. $\varpi$ is the orbit-fit parallax corrected for the zero point, $T_0$ the upward crossing of the systemic velocity, and $K_1$ the value predicted by the astrometric orbit for a dark companion where no velocity orbit is fitted. $f(M)$ sets a lower limit on the mass of the unseen companion. Uncertainties are given for $M_2$ only (68\% intervals, and the first system also has a systematic error), while all others are in the attached table.$^{*}$~Also identified by \citep{BelokurovBHs}. \label{tab:systems}}
\centering
\renewcommand{\arraystretch}{1.75}\setlength{\arraycolsep}{3pt}
\resizebox{\textwidth}{!}{$
\begin{array}{rccccccccccccc}
\hline\hline
\mbox{Gaia DR4 \texttt{source\_id}} & \mbox{BH} & G & \varpi & T_{\rm eff} & M_1 & P & T_0 - 2450000 & K_1 & e & i & a_0 & f(M) & M_2 \\
 & & \mbox{(mag)} & \mbox{(mas)} & \mbox{(K)} & (M_\odot) & \mbox{(d)} & \mbox{(BJD}_{\rm TCB}\mbox{)} & (\mbox{km\,s}^{-1}) & & \mbox{(deg)} & \mbox{(mas)} & (M_\odot) & (M_\odot) \\
\hline
4477619404565816448 & {\renewcommand{\arraystretch}{0.72}\begin{array}{c}\mbox{BH27}\\[-1.5pt]\mbox{Djoua}\end{array}} & 13.31 & 2.661 & 5840 & 0.9 & 1.312538 & 8096.852 & 383 & <0.07 & 96 & 0.124 & 7.6 & 9.4^{+0.8}_{-0.7} \pm 0.8 \\
4513533478750877184 & \mbox{BH28} & 13.36 & 0.103 & 6500 & 1.00^{b} & 60.2966^{d} & 8105.809 & 104 & 0.00 & 85 & 0.065 & 7.0 & 8.8 \\
2041023954339515648 & {\renewcommand{\arraystretch}{0.72}\begin{array}{c}\mbox{BH29}\\[-1.5pt]\mbox{Megalosaurus$^{*}$}\end{array}} & 14.90 & 0.157 & 4828 & 0.84^{a} & 601.1 & 8339.2 & 64 & 0.54 & 66 & 0.516 & 9.8 & 14.5^{+3.6}_{-2.8} \\
1960994248163670912 & {\renewcommand{\arraystretch}{0.72}\begin{array}{c}\mbox{BH30}\\[-1.5pt]\mbox{Ceratosaurus$^{*}$}\end{array}} & 15.89 & 0.473 & 4910 & 0.91^{a} & 683.7 & 8173.0 & 49 & 0.63 & 52 & 1.452 & 4.0 & 9.8^{+1.7}_{-1.4} \\
5853116770338187392 & {\renewcommand{\arraystretch}{0.72}\begin{array}{c}\mbox{BH31}\\[-1.5pt]\mbox{Oviraptor$^{*}$}\end{array}} & 14.29 & 0.505 & 4895 & 0.87^{a} & 1964.8 & 8512.3 & 95 & 0.96 & 55 & 2.813 & 3.2 & 7.5^{+1.0}_{-0.9} \\
4072369144058313216 & \mbox{BH32} & 14.18 & 0.651 & 6351 & 0.89^{a} & 3.9614 & 8099.091 & 263 & 0.03 & 66 & 0.068 & 7.5 & 11.4^{+4.6}_{-2.2} \\
4254464831022874240 & \mbox{BH33} & 13.45 & 0.525 & 4872 & 0.82^{a} & 83.653 & 8081.445 & 7 & 0.04 & 5 & 0.368 & 0.0 & 8.0^{+1.1}_{-0.9} \\
5861156055765390080 & \mbox{BH34} & 14.15 & 0.395 & 7698 & 1.37^{a} & 480.4 & 8223.0 & 40 & 0.42 & 54 & 0.776 & 2.3 & 6.4^{+0.7}_{-0.6} \\
5255027490392587136 & {\renewcommand{\arraystretch}{0.72}\begin{array}{c}\mbox{BH35}\\[-1.5pt]\mbox{Ankylosaurus$^{*}$}\end{array}} & 15.74 & 0.195 & \mbox{8000--9400} & 1.80^{a} & 1077.1 & 8197.3 & 31 & 0.57 & 39 & 0.784 & 1.9 & 10.3^{+3.8}_{-2.4} \\
1823058487259243392 & {\renewcommand{\arraystretch}{0.72}\begin{array}{c}\mbox{BH36}\\[-1.5pt]\mbox{Carnotaurus$^{*}$}\end{array}} & 15.52 & 0.400 & 6373 & 0.86^{a} & 1735.5 & 8520.7 & 47 & 0.89 & 40 & 2.142 & 1.8 & 8.3^{+2.4}_{-1.6} \\
4117171940872075520 & \mbox{BH37} & 14.76 & 0.116 & 4000 & 1^{c} & 1300.3 & 8379.1 & 32 & 0.15 & 84 & 0.401 & 4.4 & 4.4^{+0.8}_{-0.8} \\
\hline
\end{array}$
}
\vspace{2pt}\par\noindent{\footnotesize $^{a}$~Adopted from the dereddened stellar parameters of the visible star, not measured dynamically. $^{b}$~No adopted mass available: $M_1$ fixed at 1\,$M_\odot$. No uncertainty is available, and $M_2$ is larger for a more massive visible star (13--15\,$M_\odot$ for $M_1 = 5$--$7\,M_\odot$). $^{c}$~$M_1$ assumed to be 1\,$M_\odot$ for this luminous giant, for which no reliable estimate exists, and $M_2 = 5.4$ and 6.3\,$M_\odot$ for $M_1 = 2$ and 3\,$M_\odot$. $^{d}$~Circular orbit fitted to the hydrogen Paschen lines alone. $f(M)$ follows from it, and $M_2$ from $f(M)$ with the inclination of the joint fit and $M_1 = 1\,M_\odot$.\par}
\end{table*}

\section{Galactic orbits of the black hole sample}
\label{app:population}

Table~\ref{tab:population} lists the systemic velocities, Galactic actions, orbital parameters and spectroscopic metallicities of the 24 black holes with a measured systemic velocity, from this work (BH27--37) and from the \Gaia{} Collaboration \citep{GaiaBH26}, computed with \textsc{AGAMA} \citep{Agama} in the potential of \citet{McMillan2017}.

% POPULATION TABLE, plain vertical (portrait) full-width version: table* + \resizebox{\textwidth} (needs graphicx), all 15 columns, written as a math `array` (a plain tabular has a blank left margin in AASTeX).
% Missing values are \cdots. Use \begin{table} and \resizebox{\columnwidth} for a one-column float.
\begin{table*}
\caption{\textbf{Population characteristics.} Orbital period and companion mass are repeated from Table~\ref{tab:systems} for the systems of this work (first eleven rows) and taken from the Gaia Collaboration for the 26 black holes of the consortium. The systemic velocity is that of the orbit solution, and systems without one have no actions. $J_\phi < 0$ is prograde. The metallicities are the Gaia DR4 GSP-Spec (calibrated) and GSP-Phot values, which may be unreliable because of the orbital motion that smears the spectra. $^{*}$~Also identified by \citep{BelokurovBHs}.\label{tab:population}}
\centering
\renewcommand{\arraystretch}{1.7}\setlength{\arraycolsep}{2.5pt}
\resizebox{\textwidth}{!}{$
\begin{array}{rcccccccccccccc}
\hline\hline
\mbox{Gaia DR4 \texttt{source\_id}} & \mbox{BH} & P & M_2 & \alpha & \delta & d^{b} & r_{\rm peri}^{\,a} & r_{\rm apo} & J_R & J_\phi & J_z & E_{\rm tot} & \mbox{[M/H]} & \mbox{[M/H]} \\
 & & \mbox{(d)} & (M_\odot) & \mbox{(deg)} & \mbox{(deg)} & \mbox{(kpc)} & \mbox{(kpc)} & \mbox{(kpc)} & \multicolumn{3}{c}{\mbox{(kpc\,km\,s}^{-1}\mbox{)}} & (10^5\,\mbox{km}^2\,\mbox{s}^{-2}) & \mbox{GSP-Spec} & \mbox{GSP-Phot} \\
\hline
\multicolumn{15}{l}{\mbox{\textit{This work}}}\\\hline
4477619404565816448 & {\renewcommand{\arraystretch}{0.72}\begin{array}{c}\mbox{BH27}\\[-1.5pt]\mbox{Djoua}\end{array}} & 1.31254 & 9.4 & 277.268 & 7.770 & 0.38 & 7.58 & 7.99 & 1 & -1813 & 0 & -1.59 & -0.41 & -0.10 \\
4513533478750877184 & \mbox{BH28} & 60.3 & 11.0 & 287.516 & 16.960 & 9.74 & 7.74 & 9.56 & 16 & -1975 & 13 & -1.53 & -1.06 & -0.08 \\
2041023954339515648 & {\renewcommand{\arraystretch}{0.72}\begin{array}{c}\mbox{BH29}\\[-1.5pt]\mbox{Megalosaurus$^{*}$}\end{array}} & 601.1 & 14.5 & 285.212 & 29.988 & 6.35 & 5.77 & 7.88 & 26 & -1490 & 43 & -1.65 & -0.50 & -0.25 \\
1960994248163670912 & {\renewcommand{\arraystretch}{0.72}\begin{array}{c}\mbox{BH30}\\[-1.5pt]\mbox{Ceratosaurus$^{*}$}\end{array}} & 683.7 & 9.8 & 329.936 & 43.568 & 2.11 & \cdots & \cdots & \cdots & \cdots & \cdots & \cdots & \cdots & -0.33 \\
5853116770338187392 & {\renewcommand{\arraystretch}{0.72}\begin{array}{c}\mbox{BH31}\\[-1.5pt]\mbox{Oviraptor$^{*}$}\end{array}} & 1965 & 7.5 & 217.337 & -63.819 & 1.98 & 6.89 & 7.07 & 0 & -1621 & 1 & -1.65 & -1.32 & -0.05 \\
4072369144058313216 & \mbox{BH32} & 3.96137 & 11.4 & 282.511 & -26.236 & 1.54 & 6.73 & 10.19 & 58 & -1887 & 8 & -1.54 & -0.24 & 0.04 \\
4254464831022874240 & \mbox{BH33} & 83.7 & 8.0 & 286.064 & -4.616 & 1.91 & 6.53 & 8.42 & 20 & -1714 & 1 & -1.61 & 0.12 & -0.01 \\
5861156055765390080 & \mbox{BH34} & 480.4 & 6.4 & 185.854 & -65.552 & 2.53 & 5.92 & 7.30 & 12 & -1516 & 1 & -1.68 & -1.16 & -0.12 \\
5255027490392587136 & {\renewcommand{\arraystretch}{0.72}\begin{array}{c}\mbox{BH35}\\[-1.5pt]\mbox{Ankylosaurus$^{*}$}\end{array}} & 1077 & 10.3 & 155.033 & -59.816 & 5.13 & \cdots & \cdots & \cdots & \cdots & \cdots & \cdots & \cdots & 0.23 \\
1823058487259243392 & {\renewcommand{\arraystretch}{0.72}\begin{array}{c}\mbox{BH36}\\[-1.5pt]\mbox{Carnotaurus$^{*}$}\end{array}} & 1735 & 8.3 & 300.067 & 19.485 & 2.50 & \cdots & \cdots & \cdots & \cdots & \cdots & \cdots & \cdots & -0.01 \\
4117171940872075520 & \mbox{BH37} & 1300 & 4.4 & 265.507 & -22.248 & 8.62 & 0.52 & 1.56 & 24 & 102 & 65 & -2.48 & -0.49 & -0.27 \\
\hline\multicolumn{15}{l}{\mbox{\textit{Gaia Collaboration black holes}}}\\\hline
4373465352415301632 & \mbox{BH1} & 185.4 & 8.7 & 262.171 & -0.581 & 0.47 & 5.86 & 9.42 & 69 & -1692 & 2 & -1.60 & -0.11 & -0.12 \\
5870569352746779008 & \mbox{BH2} & 1277 & 8.9 & 207.570 & -59.239 & 1.18 & 6.47 & 7.59 & 7 & -1624 & 0 & -1.65 & -0.20 & 0.14 \\
4318465066420528000 & \mbox{BH3} & 4400 & 31.1 & 294.828 & 14.931 & 0.59 & 6.79 & 19.54 & 492 & 2254 & 125 & -1.30 & -1.64 & -1.87 \\
6081751760764752640 & \mbox{BH4} & 1.87779 & 8.3 & 199.561 & -49.646 & 0.77 & 7.79 & 8.36 & 2 & -1875 & 3 & -1.57 & -4.31 & -0.17 \\
269409795101728128 & \mbox{BH5} & 1174 & 12.8 & 83.300 & 57.206 & 1.42 & \cdots & \cdots & \cdots & \cdots & \cdots & \cdots & \cdots & -1.26 \\
482419939396318208 & \mbox{BH6} & 2951 & 9.8 & 72.542 & 65.934 & 0.80 & \cdots & \cdots & \cdots & \cdots & \cdots & \cdots & \cdots & -1.00 \\
1107730481491145216 & \mbox{BH7} & 1821 & 14.3 & 90.628 & 71.249 & 2.12 & \cdots & \cdots & \cdots & \cdots & \cdots & \cdots & \cdots & -0.26 \\
1857856724589659776 & \mbox{BH8} & 1828 & 11.0 & 312.382 & 28.389 & 1.53 & \cdots & \cdots & \cdots & \cdots & \cdots & \cdots & -0.25 & -0.03 \\
1967933059893033472 & \mbox{BH9} & 1333 & 10.2 & 323.781 & 43.511 & 2.63 & 6.71 & 12.30 & 133 & -2028 & 12 & -1.48 & \cdots & -0.35 \\
2047645660063606144 & \mbox{BH10} & 1820 & 8.9 & 297.727 & 35.697 & 2.28 & 2.55 & 8.17 & 251 & -907 & 2 & -1.77 & \cdots & -1.00 \\
2078568806098099840 & \mbox{BH11} & 164.1 & 7.9 & 298.507 & 43.116 & 1.14 & \cdots & \cdots & \cdots & \cdots & \cdots & \cdots & \cdots & 0.13 \\
2898663433685425024 & \mbox{BH12} & 1790 & 9.4 & 97.001 & -28.051 & 0.55 & 7.25 & 10.25 & 42 & -1985 & 1 & -1.52 & 0.03 & -0.11 \\
3454703849879783936 & \mbox{BH13} & 1147 & 6.0 & 87.127 & 34.605 & 2.16 & 8.76 & 11.11 & 22 & -2272 & 4 & -1.46 & \cdots & -0.09 \\
4103755493819511168 & \mbox{BH14} & 1237 & 9.7 & 278.965 & -14.053 & 1.80 & 6.42 & 8.82 & 32 & -1735 & 0 & -1.60 & -0.55 & 0.36 \\
4144158418573343744 & \mbox{BH15} & 2621 & 37.4 & 270.821 & -17.475 & 2.69 & 0.29 & 5.76 & 376 & 122 & 22 & -2.02 & -1.85 & 0.14 \\
4235627310590648832 & \mbox{BH16} & 925.5 & 7.6 & 298.178 & -0.232 & 0.81 & 2.51 & 7.69 & 213 & -855 & 26 & -1.79 & -1.03 & -0.00 \\
4306674419080509312 & \mbox{BH17} & 21.6 & 7.8 & 285.455 & 6.677 & 0.78 & 7.64 & 9.15 & 11 & -1943 & 0 & -1.55 & -1.33 & -0.01 \\
4631221011454900864 & \mbox{BH18} & 1902 & 17.2 & 5.393 & -80.907 & 1.11 & 5.77 & 8.29 & 37 & -1567 & 13 & -1.64 & -1.70 & 0.03 \\
4649839827835173120 & \mbox{BH19} & 622.0 & 7.0 & 77.420 & -73.494 & 1.22 & 4.37 & 8.09 & 93 & -1292 & 22 & -1.70 & \cdots & 0.32 \\
4794771545020267136 & \mbox{BH20} & 586.0 & 7.8 & 88.604 & -48.532 & 1.20 & \cdots & \cdots & \cdots & \cdots & \cdots & \cdots & \cdots & -0.39 \\
4967649197068254080 & \mbox{BH21} & 172.8 & 10.2 & 32.148 & -37.376 & 0.20 & \cdots & \cdots & \cdots & \cdots & \cdots & \cdots & \cdots & -3.42 \\
5318768172295153664 & \mbox{BH22} & 104.2 & 12.1 & 123.102 & -56.880 & 0.96 & 7.05 & 8.32 & 9 & -1775 & 3 & -1.60 & -2.43 & -0.07 \\
5370984769776187008 & \mbox{BH23} & 2144 & 7.5 & 177.902 & -49.367 & 1.37 & \cdots & \cdots & \cdots & \cdots & \cdots & \cdots & \cdots & 0.06 \\
5599968713481553664 & \mbox{BH24} & 2117 & 9.2 & 114.344 & -28.918 & 1.51 & \cdots & \cdots & \cdots & \cdots & \cdots & \cdots & \cdots & -0.35 \\
5842914917272391424 & \mbox{BH25} & 1397 & 7.4 & 189.232 & -71.693 & 1.45 & \cdots & \cdots & \cdots & \cdots & \cdots & \cdots & \cdots & -0.10 \\
6905816175086865792 & \mbox{BH26} & 1984 & 8.1 & 306.624 & -8.834 & 0.30 & 7.23 & 11.64 & 84 & -2084 & 4 & -1.48 & -1.15 & 0.16 \\
\hline
\end{array}$
}
\vspace{2pt}\par\noindent{\footnotesize $^{a}$~Computed with \textsc{AGAMA} \citep{Agama} in the potential of \citet{McMillan2017}, with the Sun at $R_\odot = 8.224$~kpc and $z_\odot = 2.8$~pc, peculiar velocity $(11.10, 7.20, 7.25)$~km\,s$^{-1}$ and $v_c = 243$~km\,s$^{-1}$. The pericenter and apocenter come from a 3~Gyr orbit integration. $^{b}$~Parallaxes are corrected for the zero point and, for the long-period astrometric orbits, come from the orbit fit. The distance is $d = 1/\varpi$.\par}
\end{table*}

\bibliographystyle{bibtex/aa}
\bibliography{refs}

\end{document}